\documentclass[apj,twocolumn,twocolappendix]{openjournal}
\usepackage{amsmath}
\usepackage{amsthm}
\usepackage{amsfonts}
\usepackage{amssymb}
\usepackage{booktabs}
\usepackage{multirow}
\usepackage{xspace}
\usepackage{orcidlink}
\usepackage[T1]{fontenc}   

\usepackage{hyperref}
\hypersetup{
    unicode, 
    colorlinks=true,
    linkcolor=linkcolor,
    citecolor=linkcolor,
    filecolor=linkcolor,
    urlcolor=linkcolor,
}
\usepackage{color,colortbl}
\definecolor{linkcolor}{rgb}{0.0,0.3,0.5}
\usepackage{soul}
\usepackage{setspace}
\newcommand{\Msun}{M_\odot}
\newcommand{\Lsun}{L_\odot}
\newcommand{\Mearth}{M_\oplus}

\newcommand{\aDW}{\alpha_{\rm DW}}
\newcommand{\vfrag}{v_{\rm frag}}
\newcommand{\Zmid}{Z_{\rm mid}}
\newcommand{\St}{\mathrm{St}}
\newcommand{\Sc}{\mathrm{Sc}}
\newcommand{\ms}{\ensuremath{\,\mathrm{m\,s^{-1}}}}

\shorttitle{Dust, Pebbles, and Planetesimals}
\shortauthors{J. P. Williams}

\begin{document}

\title{The Mass Budget of Planet Forming Disks: Dust, Pebbles, and Planetesimals}
\author{Jonathan P. Williams\orcidlink{0000-0001-5058-695X}}
\email{jw@hawaii.edu}
\affiliation{Institute for Astronomy, University of Hawai`i, Honolulu, HI 96822, USA}

\begin{abstract}
Planet formation begins with the growth of micron-sized dust grains to pebbles that decouple from the gas, concentrate into dense clumps, and collapse into planetesimals.
Following the evolution of the solid content is critical to understanding the relevant physical processes and for interpreting ALMA observations which are essentially blind to particles with sizes greater than about a millimeter.
We create a one-dimensional model that forms a disk from a collapsing core and track the mass budget as it evolves through viscous and wind-driven surface accretion, grain growth and fragmentation, vertical settling and radial drift, ice sublimation and condensation, and planetesimal formation by the streaming instability. 
We confirm previous results on pebble pileup at the water snowline and subsequent planetesimal formation if grains are robust to fragmentation and dust diffusion is low. We also show that planetesimal formation can occur over a much wider range of radii and with more fragile grains in pressure bumps, reaching $\sim 200\,\Mearth$ within 1\,Myr and dominating the solid mass budget.
If icy grains are not stickier than rocky grains, however, no planetesimals form.
We show that millimeter continuum observations underestimate the dust mass by as much as order of magnitude throughout the Class I and early Class II disk evolutionary stages, up to about 1\,Myr, due to high optical depth. The observations are more reliable measures of the dust mass in older Class II sources, $\gtrsim 2$\,Myr, but not of the total (gas dominated) disk mass.
High resolution, high fidelity observations coupled with disk population synthesis are a  promising way to study the hidden mass budget in planet-forming disks.
\end{abstract}

\section{Introduction}
\label{sec:intro}
The formation of a solar mass star includes the delivery of about $4000\,M_\oplus$ of solids from the interstellar medium (ISM). Some of the dust lands directly onto the star during the early core collapse stage but most passes through a rotationally supported disk. In this disk, the ISM dust grains grow from microns to millimeters and the ratio of their mass to surface area increases. Eventually their inertia overcomes drag and the large grains decouple from the gas. This is quantified through the Stokes number and the decoupled particles are termed ``pebbles''.

The lack of pressure support results in the pebbles settling to the disk midplane and drifting inwards, leading to a localized increase in the solid-to-gas ratio. This, in turn, may trigger the streaming instability whereby pebbles clump together and gravitationally collapse to form planetesimals. This is the first step towards planet formation and there are several lines of evidence that show this occurred very early in our Solar System's history \citep{2024come.book...63S,2024A&A...691A.147M}.

Radiometric dating of iron meteorites shows when large, differentiated bodies formed relative to the first solids, calcium aluminum inclusions (CAIs), in the Solar System.
As the parent body of an iron core needs to be tens of kilometers in radius for $^{26}$Al heating to melt its interior, these meteorites are fractured planetesimals.
Moreover, these differentiated meteorites break into families, non-carbonaceous (NC) and carbonaceous (CC), that are isotopically distinct \citep[the ``NC-CC isotope dichotomy''; reviewed by][]{2020SSRv..216...55K}. The ages of the NC meteorites formed $\sim 0.3-1.8$\,Myr after the CAIs and before the CC meteorites with post-CAI ages of $\sim 2.2-2.8$\,Myr \citep{2017PNAS..114.6712K}.
This shows that the first planetesimals formed shortly after disk formation and continued during its subsequent evolution but in two spatially separated reservoirs, plausibly held apart by Jupiter if its $\sim 20\,\Mearth$ core formed within $\sim 1$\,Myr.

Indirect evidence for rapid planetesimal formation also lies in the low masses of dust in disks, such as measured with the Atacama Large Millimeter Array (ALMA). Even before ALMA, it was known that disks appear to have dust masses well below the canonical minimum mass solar nebula level, $30\,M_\oplus$, defined from a lower limit to the mass of solids in the Solar System \citep{2010MNRAS.407.1981G}. More generally, Class II disks around young ($\sim 2$\,Myr old) stars generally lack sufficient dust to grow into the observed exoplanet population \citep{2018A&A...618L...3M}.
A likely interpretation is that most of the solids have already grown into large pebbles and planetesimals that are essentially invisible at millimeter wavelengths by the time a newly born star becomes optically visible.

A key question is how much dust grows into pebbles and how many pebbles turn into planetesimals after a disk forms and as it accretes onto the star. This is critical to reconciling the story of our own Solar System with the ever more detailed ALMA observations of planet-forming disks. There is a large literature on various aspects of this topic \citep[e.g.,][]{2005A&A...442..703H, 2010A&A...513A..79B, 2016A&A...594A.105D, 2018A&A...614A..62D, 2022A&A...668A.104S, 2025A&A...696A.162H, 2026PASJ...78.1914K} extending to implications for protoplanet composition \citep{2026MNRAS.551g1510W}.

Despite such a large body of work, this paper revisits the question as there are continuing advances in our understanding of relevant disk physical processes.
In addition, artificial intelligence (AI) now allows the ingestion of their results and the coding of a model that incorporates individual elements from multiple contributions together.
This paper is intended to be a demonstration of how this powerful technology opens access to complex analysis to those with broad domain knowledge but limited theoretical experience.

We create a simple parametric framework to understand the particular disk conditions that can produce a substantial population of planetesimals at early times, within 0.5--1\,Myr, during the late Class I / early Class II evolutionary stages of disk evolution when the growing protostar is emerging from its birth core.
\S\ref{sec:model} describes and parameterizes the formation and evolution of the gas disk, dust growth and fragmentation, and the effect of the snowline.
\S\ref{sec:planetesimals} gives a simple prescription for planetesimal formation and shows that they can indeed form but only at the snowline and only for a narrow set of conditions.
\S\ref{sec:ring} adds a pressure bump to the smooth disk model and shows that planetesimals can form quickly over a range of radii and much less restrictive disk properties.
Finally \S\ref{sec:observations} discusses the observational properties of the modeled disks and \S\ref{sec:summary} summarizes the findings.

\section{Smooth disk model}
\label{sec:model}
We model the evolution of the gas and solids (dust, pebbles, and planetesimals) in an azimuthally symmetric disk produced by a spherically symmetric collapsing core onto a protostar that ultimately becomes a $1\,\Msun$ main sequence star.

\subsection{Core collapse}
The initial conditions are a $0.01\,\Msun$ seed protostar in a collapsing core.
Following \citet{2025A&A...697A..84N}, the core mass (and therefore infall rate) decays exponentially,
\begin{equation}
M_{\rm core}(t)=M_{\rm core,0}\,2^{-t/t_H},
\end{equation}
where $t_H$ is the half-life.
We set this to $5\times 10^4$\,yr based on the lifetime of the Class 0 stage of protostellar evolution from \citet{2018A&A...618A.158K}, as this corresponds to when most of the mass is in the core rather than the star.
As some mass is lost through MHD winds the initial core mass is $M_{\rm core,0}=1.25\,\Msun$ (iteratively determined to produce a solar mass star at the end of the calculation).

The cumulative amount of mass that has fallen in is $M_{\rm infall} = M_{\rm core,0}-M_{\rm core}$. This lands within its centrifugal radius, $r_{\rm cent}$ \citep{1976ApJ...210..377U}, which increases as $M_{\rm infall}^3$ as for the collapse of a rotating singular isothermal sphere \citep{1984ApJ...286..529T}. Therefore,
\begin{equation}
r_{\rm cent}(t) = r_{\rm cent,f}(1-2^{-t/t_H})^3,
\end{equation}
where $r_{\rm cent,f}$ is the final centrifugal radius reached at the end of core collapse. For our fiducial models, we set $r_{\rm cent,f}=30$\,au. The centrifugal radius is very small, $\sim 4$\,au, at the end of the Class 0 stage but grows rapidly to over 20\,au by 0.2\,Myr and is within one percent of its asymptotic value of 30\,au by 0.5\,Myr \citep[at the end of the Class I/Flat stage][]{2018A&A...618A.158K}.

We do not include protostellar jets and outflows in our model. Jets are launched very close to the star, at or near the disk inner edge and do not affect the outer disk evolution and dust transport. The extended molecular outflows consist mostly of swept-up material from the surrounding envelope and does not contribute to the collapse. We therefore interpret $M_{\rm core,0}$ as the mass that falls onto the star–disk system, not the total mass of the parent core, which may be $\sim 3$ times larger for typical core-to-star efficiencies \citep{2007A&A...462L..17A}.

\subsection{Disk gas}
\label{sec:disk_gas}
\subsubsection{Surface density}
Core collapse adds mass to the disk at a radially dependent rate,
\begin{equation}
\frac{\partial\Sigma_{\rm in{}}}{\partial t} =
\frac{dM_{\rm in}}{dt}\times
\frac{dF/dr}{2\pi r}
\end{equation}
where $F(r)=1-[1-(r/r_{\rm cent,f})^{1/2}]^{1/2}$ is the fraction landing inside $r$ \citep{1976ApJ...210..377U}. We set an inner edge of 0.1\,au, inside of which all material counts as directly landing onto the star.

The gas surface density evolves under turbulent viscosity and a magnetized wind \citep{1974MNRAS.168..603L, 2022MNRAS.512.2290T},
\begin{multline}
\frac{\partial\Sigma_g}{\partial t} =
\frac{\partial\Sigma_{\rm in{}}}{\partial t} +
\frac{3}{r}\frac{\partial}{\partial r}\left[r^{1/2}\frac{\partial}{\partial r}\left(\nu\Sigma_g r^{1/2}\right)\right]\\
+ \frac{3}{2r}\frac{\partial}{\partial r}\left(\frac{\aDW\Sigma_g c_s^2}{\Omega}\right)
- \frac{3\aDW\Sigma_g c_s^2}{4(\lambda-1)\Omega r^2}.
\label{eq:gas}
\end{multline}
The viscosity, $\nu=(\alpha_{\rm SS}+\alpha_{\rm GI})c_s^2/\Omega$, includes the standard \citet{1973A&A....24..337S} parameter and a gravitational instability term, $\alpha_{\rm GI}=\min(e^{-Q^4},0.1)$ \citep{2010ApJ...713.1134Z} where the Toomre $Q=c_s\,\Omega/\pi G \Sigma_g$. $c_s=(k_B T/\mu m_{\rm H})^{1/2}$ is the sound speed, $\mu=2.34$ is the mean molecular weight, and $\Omega=(GM_*/r^3)^{1/2}$ is the Keplerian angular velocity.
 
The last two terms in equation~\ref{eq:gas} describe the wind driven accretion and mass loss rates. They both depend on $\aDW$ which is a measure of the strength of the wind torque relative to the midplane thermal pressure. Following \citet{2022MNRAS.512L..74T}, we allow the wind torque to strengthen as the disk drains, $\aDW\propto M_{\rm disk}^{-\omega}$, where
$M_{\rm disk}$ is the disk mass and $\omega$ relates to how fast the magnetic field dissipates. 
We bound $\aDW$ both at early times as \citet{2022MNRAS.512L..74T} compared their models with Class II disks and at late times when the disk mass is very low,
\begin{equation}
\aDW(t) =
\begin{cases}
\alpha_{\rm DW,0}, & t < t_{\rm ref},\\[4pt]
\min\!\left[\left(\dfrac{M_{\rm disk}(t)}{M_{\rm ref}}\right)^{-\omega},\; 100\right]\alpha_{\rm DW,0}, & t \ge t_{\rm ref},
\end{cases}
\label{eq:alphadw}
\end{equation}
where $t_{\rm ref}$ is the time at which 90\% of the core has fallen in, and $M_{\rm ref} = M_{\rm disk}(t_{\rm ref})$. This occurs at 0.17 Myr for $t_H=5\times 10^4$\,yr and roughly corresponds to the end of the embedded Class I evolutionary stage. The wind  then decreases in strength as the the disk transitions (with a flat mid-infrared SED) to the Class II stage around an optically visible pre-main sequence star.

For our models, we set $\alpha_{\rm SS}=3\times 10^{-4}, \alpha_{\rm DW,0}=10^{-3}$ and $\omega=0.5$, consistent with a disk population synthesis comparison to the AGE-PRO survey \citep{2025ApJ...989....7T} and observational limits from line broadening and dust settling \citep[see][for a review]{2023NewAR..9601674R}.
The magnetic lever arm is less well constrained and we adopt $\lambda=5$ which is within the range derived for winds. In our models, this gives a time-integrated ratio of wind mass loss to stellar accretion of 0.54 in the Class II phase, which is close to that inferred in the AGE-PRO analysis.

We neglect photoevaporation. Internal photoevaporation removes gas at $\lesssim 10^{-8}\,\Msun\,{\rm yr}^{-1}$ \citep[see, e.g.][]{2019MNRAS.487..691P} which is comparable to the viscous accretion and wind rates after $\sim 2$\,Myr in our model, while we focus on planetesimal formation in the first Myr. We also assume an environment without strong external UV fields.

\begin{figure*}[t]
\centering
\includegraphics[width=\textwidth]{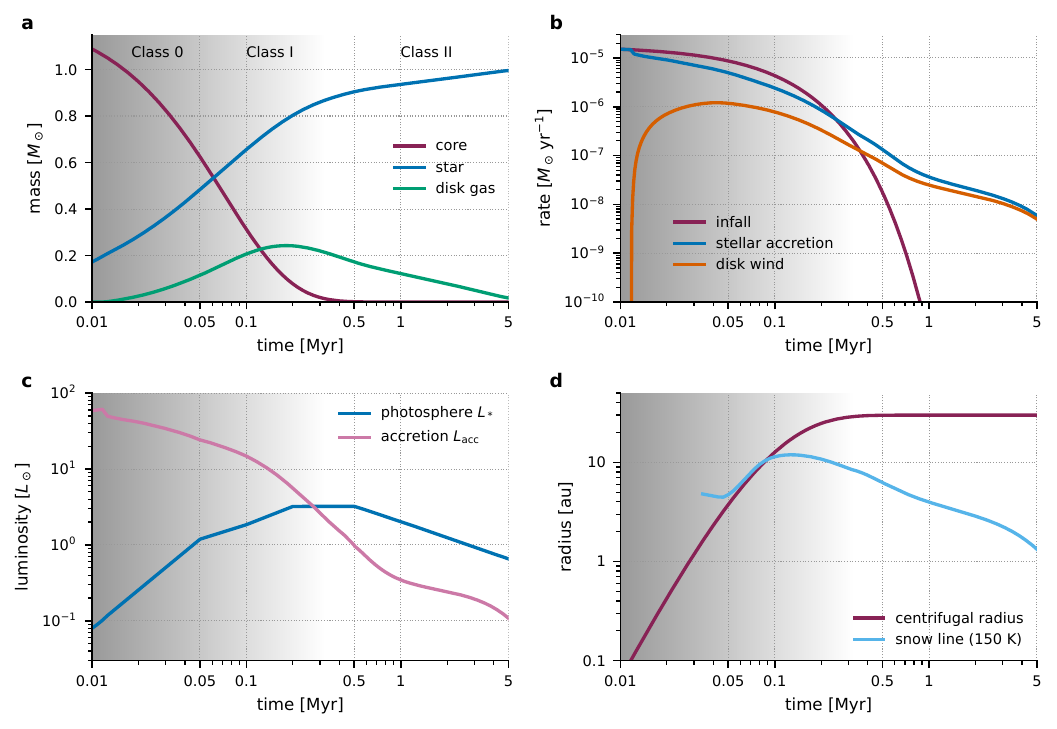}
\caption{The evolution of the core, star, and gas disk in the fiducial model.
Top left (panel a): Masses of the core, star, and gas disk;
Top right (panel b): Rates of mass infall, stellar accretion, and wind loss;
Bottom left (panel c): Luminosity of stellar photosphere and accretion;
Bottom right (panel d): Disk centrifugal radius and location of the the 150\,K water snow line.
\label{fig:gas}}
\end{figure*}

\subsubsection{Temperature}
\label{sec:temperature}
The temperature of the gas is a critical parameter in the disk dynamics and the dust composition by defining the location of the water snowline. Because the pebbles and planetesimals lie close to the midplane where the temperature does not vary strongly with height, we assume a vertically isothermal profile.
The temperature is set by a combination of heating due to stellar irradiation and viscous dissipation, $T^4 = T_{\rm irr}^4 + T_{\rm visc}^4$, with a ceiling of 1500\,K representing dust sublimation.

The disk is irradiated by the photosphere and by accretion onto the star. The protostellar luminosity and radius, $L_*(t)$ and $R_*(t)$, follow the $1\,\Msun$ track of \cite{2025A&A...697A..84N}, who in turn used the \citet{2015A&A...577A..42B} models.
 Photospheric luminosity grows rapidly during the embedded Class 0 and I phases and peaks at $3.2\,\Lsun$ at 0.5 \, Myr, before steadily dropping throughout the Class II phase to $0.65\,\Lsun$ at the 5 \, Myr end point of the model.
The accretion luminosity, $L_{\rm acc} = 0.8 G M_* \dot M_*/R_*$, dominates during the embedded phase, reaching tens of $\Lsun$, but drops below the photospheric luminosity as the core is used up near the end of the Class I phase.
The irradiation temperature follows the passive-disk prescription, $\sigma_{\rm SB}T_{\rm irr}^4 = \psi L/(8\pi r^2)$, with $\psi=0.03$ \citep[e.g.,][]{2018ApJ...869L..46D} where $L = L_* + L_{\rm acc}$.

Viscous heating follows \cite{1994ApJ...421..640N}, $\sigma_{\rm SB}T_{\rm visc}^4=\frac98\Sigma_g\nu\Omega^2(3\tau/8+1/2\tau)$, with $\tau=\kappa\Sigma_g/2$ and $\kappa$ is the Rosseland mean opacity of \citet{1994ApJ...427..987B}. Wind-driven accretion is assumed to deposit its energy in the disk surface and does not heat the midplane \citep{2019ApJ...872...98M}.

Both viscosity and opacity depend on temperature, so the calculation is performed iteratively at each radius cell for each time step.
For numerical stability, $Q$ and $\alpha_{\rm GI}$ are evaluated with $\Sigma_g$ averaged over a Gaussian with width equal to the scale height, solved together with the temperature it produces, and relaxed toward this value over one orbital period.
Finally, viscous heating is neglected where $\Sigma_g < 10^{-6}$\,g\,cm$^{-2}$, in cells that contain essentially no gas.

Figure~\ref{fig:gas} plots the evolution of the core, star, and gas disk. The core mass declines exponentially, and the star rapidly gains mass during the embedded Class 0 and I phases. The stellar luminosity is dominated by accretion during this time. The centrifugal radius increases rapidly and the disk gains mass, peaking at $0.24\,\Msun$ at 0.2\,Myr and falling to $0.12\,\Msun$ at 1\,Myr in the early Class II phase.
Over 5 Myr, $1\,\Msun$ of the core mass ends up in the star and $0.25\,\Msun$ leaves in the disk wind. The stellar mass accretion rate is of order
$10^{-7}\,\Msun\,{\rm yr}^{-1}$ for very young, $\sim 0.5$\,Myr, optically visible stars and $10^{-8}\,\Msun\,{\rm yr}^{-1}$ for mature Class II systems, $\sim 3$\,Myr, and drops to $6\times 10^{-9}\,\Msun\,{\rm yr}^{-1}$ at the 5\,Myr end of the model calculation.
The wind mass loss rate is about a factor of 2 lower than the accretion rate throughout the Class II phase, but starts to become relatively stronger at late times.
The radius where the midplane temperature falls below 150\,K, a proxy for the water snow line, sits at $8-11$\,au during infall, then moves inward from 4\,au at 1\,Myr to 1.5\,au at 5\,Myr.

\subsection{Disk dust}
The high densities and low turbulence in the disk promote rapid growth of the dust grains which then vertically settle to the midplane and drift radially inwards.
As the model is vertically isothermal, the vertical profile of the gas is Gaussian with scale height $H_g=c_s/\Omega$.
The dust scale height is lower by a factor that depends on the midplane Stokes number,
\begin{equation}
\St=\frac{\pi}{2}\frac{\rho_s a}{\Sigma_g}
\end{equation}
(where $\rho_s$ is the density of the dust grain and $a$ is its radius), and the vertical dust diffusivity, $\delta_z$,
\begin{equation}
H_d=H_g\sqrt{\frac{\delta_z}{\delta_z+\St}}.
\label{eq:dust_scale_height}
\end{equation}
\citep[e.g.][]{2024ARA&A..62..157B}.
Dust-settling constraints constrain $\delta_z\simeq 10^{-4}$ \citep{2016ApJ...816...25P, 2025PASP..137j3001V}.

Our initial conditions, in the collapsing core, are $a_0=1$\,$\mu$m sized-grains with a dust-to-gas mass ratio, $Z=10^{-2}$. We follow grain growth, fragmentation and drift with {\tt TriPoD} \citep{2024A&A...691A..45P}, which describes the dust at each radius with a small and large population and an evolving maximum grain size, $a_{\rm max}$, limited by the fragmentation velocity, $\vfrag$. Collision velocities are the quadrature sum of Brownian motion, turbulence \citep{2007A&A...466..413O}, differential radial and azimuthal drift, and settling. We re-implemented the method from the published equations, following the public {\tt TriPoDPy} code where these leave details open, and checked it against {\tt TriPoDPy} for two test disks. We then added terms to allow for the back-reaction of the dust \citep{1986Icar...67..375N}, compositional changes across the water snowline, and surface accretion \citep{2025PASJ...77..162O}, that can each play a significant role in planetesimal formation.

\subsubsection{Snowline and water vapor}
The dust in the cold, collapsing core is made of refractory material (silicates and carbonaceous matter) and ice (water, CO$_2$, and CO). We assume a ratio of water ice to total dust mass, $f_{\rm ice}=50$\%, as in \citet{2018A&A...614A..62D}.
Grains that land inside the snowline or later drift inward across it lose their ice, which becomes vapor in the gas. The vapor then moves with the gas where it is can be accreted onto the star, carried off by the disk wind, or diffuses back across the snowline \citep[the cold finger effect;][]{2004ApJ...614..490C}.
We only track the water here.

We equate the radial dust diffusivity with its vertical counterpart, $\delta_r=\delta_z=\alpha/3$ where $\alpha=\alpha_{\rm SS}+\alpha_{\rm GI}$.
This is appropriate for nearly isotropic turbulence whose total velocity variance is $\alpha c_s^2$ \citep{2025PASJ...77..162O}, and corresponds to a Schmidt number of 3 which is within the range found in simulations of magnetized disk turbulence \citep{2006MNRAS.370L..71J, 2015ApJ...801...81Z} and, as noted above, consistent with observations of dust disk scale heights.

The water ice and vapor are brought into equilibrium at a pressure
$P_{\rm eq}=1.14\times10^{13}\exp(-6062\,{\rm K}/T)$\,dyn\,cm$^{-2}$ \citep{1991Icar...90..319L}.
We account for the change in the dust populations due to sublimation and condensation by adjusting the maximum grain size by the cube root of the mass gained or lost as ice in the {\tt TriPoD} formulation.
For instance, a grain that is half ice by mass shrinks by 21\% in radius when all its ice sublimates but its density remains the same.

The most important effect of the snowline is the change in the fragmentation velocity. This directly affects the maximum grain size, $a_{\rm max}$, which relates to the amount of solids that feel gas-dust drag, and ultimately relates to the rate and efficiency of planetesimal formation. If icy grains are stickier than ice-free refractory (hereafter rocky) grains, the snow line divides the disk into a fragile inner region and a sticky outer one. In our fiducial model, we set $v_{\rm rock}=1$\,\ms\ for rocky grains \citep{2008ARA&A..46...21B} and $v_{\rm ice}=10$\,\ms\ for ice-coated grains \citep{2015ApJ...798...34G} and a mass weighted mixture,
\begin{equation}
\vfrag = v_{\rm rock} + (v_{\rm ice} - v_{\rm rock})\times \min(f/f_{\rm ice},1)
\end{equation}
where $f$ is the ice mass fraction of the dust summed over the two {\tt TriPoD} populations \citep{2018A&A...620A.134S}. 
However, the ability of ice grains to withstand high fragmentation velocities at outer-disk temperatures is experimentally unsettled \citep{2019ApJ...873...58M, 2020MNRAS.498.1801K} and we examine the dependence of the results on $v_{\rm ice}$ in \S\ref{sec:parameter_exploration}.

\subsubsection{Surface accretion}
Motivated by the possible fragility of icy dust grains, \citet{2025PASJ...77..162O} discussed loss of gas in the dust-poor upper disk layer as an important mechanism for increasing the global dust-to-gas ratio and enhancing planetesimal formation.
Due to higher ionization from stellar radiation, the disk surface is better coupled to the magnetic field than the midplane. MHD winds that remove angular momentum therefore lead an inward accretion flow concentrated in a thin layer near the disk surface, at a height of a few $H_g$ \citep{2013ApJ...769...76B, 2015ApJ...801...84G}. This region contains small dust grains but is depleted of larger particles that have settled. The normalized dust mass fraction in this surface layer, $C_{\rm surface}=(\rho_d/\rho_g)/(\Sigma_d/\Sigma_g)$, is a function of its Stokes number,
\begin{equation}
C_{\rm surface}\approx\frac{H_g}{H_d}\exp\left(-\frac{\St}{\delta_z}\Big[\exp (z_s^2/2H_g^2)-1\Big]\right),
\end{equation}
where $z_s$ is the height of the thin surface layer \citep{2025PASJ...77..162O}.
This is set to $3H_g$ in the fiducial model, where the gas density is almost two orders of magnitude lower than the midplane.
The size-dependent dust fraction is then removed at the stellar accretion rate calculated in \S\ref{sec:disk_gas} in each radius cell and at each time step.

\subsection{Surface density profiles}
\label{sec:profiles}
\begin{figure*}
\centering
\includegraphics[width=\textwidth]{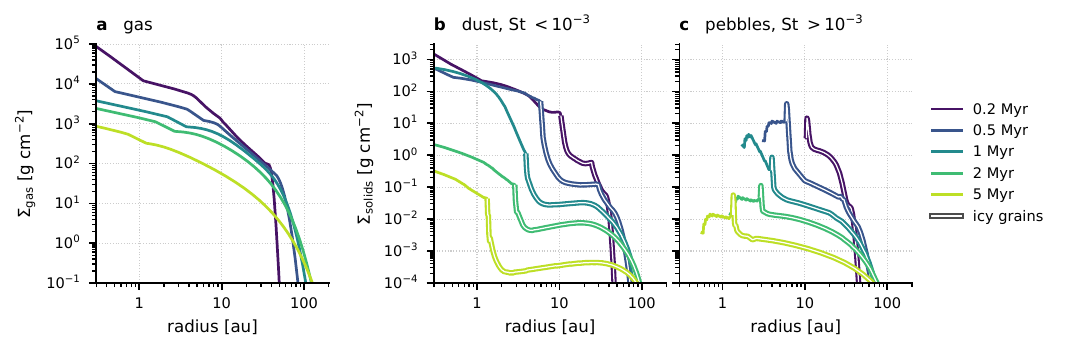}
\caption{The surface density of gas, dust, and pebbles as a function of time.
The leftmost panel shows the gas; the middle panel shows the small dust particles that follow the gas; and the rightmost panel shows the particles with Stokes number $>10^{-3}$ that decouple from the gas (pebbles). The different colors correspond to different times and the double width lines with a white core mark where ice is at least 10\% of the dust mass.
\label{fig:dust}}
\end{figure*}

Our model incorporates many effects from previous work but puts them all together to specifically study the mass budget of the solids for particles of different sizes. The parameters and their fiducial values are listed in Table~\ref{tab:params}.

The radial profiles of the gas and dust, split by Stokes number and color-coded by time after collapse, are plotted in Figure~\ref{fig:dust}. The gas surface density decreases with time as gas accretes onto the star or is lost in the wind, and the disk viscously spreads outward. The small changes in the slope are caused by the discrete changes in the opacity prescription at different temperatures. These change the viscosity and therefore the accretion speed at corresponding radii. The dust profiles are quite different to the gas and also for different Stokes numbers but they all show strong features across the snowline which moves inward as the accretion luminosity drops.

Small dust particles, with St\ $<10^{-3}$, are well coupled to the gas. In the warm inner disk, there is no ice and the fragmentation velocity is low. Most of the dust grains are small and they drift slowly leading to a pile-up in the inner disk. Eventually, $\sim 1$\,Myr after the infall ends, this dusty inner region drains onto the star. Beyond the snowline, grain growth and ice stickiness reduces the surface density of these small particles. The flat or slightly rising profiles here is due to faster drift speeds at smaller radii.

Pebbles, defined here as having St\ $>10^{-3}$, feel significant gas drag and drift faster than the small dust particles. The tracks end at the defining Stokes number cutoff, not because large grains simply stop there. 
Since this is inside the snowline, the fragmentation velocity is $\vfrag=1$\,\ms\, and the maximum particle size is limited to $\St_{\rm frag}=\vfrag^2/3\alpha c_s^2\simeq 10^{-3}$ for $\alpha=3\times10^{-4}$ at 250\,K.
The tracks stop at this isotherm at each labeled time.
The spike in the surface density at the snowline is because of the cold finger effect (recondensation of outward diffusing water vapor) and the slower drift speeds of fragmented rocky grains produced by ice sublimation \citep{2010A&A...513A..79B, 2011ApJ...728...20S}.
Beyond the snowline, the surface density decreases with time because pebble drift drains the disk as core collapse exponentially declines.

\begin{table}
\centering
\caption{Fiducial model parameters}
\label{tab:params}
\begin{tabular}{llc}
\toprule
Parameter & Symbol & Value \\
\midrule
Initial core mass & $M_{\rm core,0}$ & $1.25\,M_\odot$ \\
Core mass half-life & $t_H$ & $5\times10^{4}$\,yr \\
Final centrifugal radius & $r_{\rm cent,f}$ & 30\,au \\
Turbulent viscosity & $\alpha_{\rm SS}$ & $3\times10^{-4}$ \\
Initial wind torque & $\alpha_{\rm DW,0}$ & $10^{-3}$ \\
Magnetic lever arm & $\lambda$ & 5 \\
Wind torque decline & $\omega$ & 0.5 \\
Irradiation grazing angle & $\psi$ & 0.03 \\
Core dust-to-gas mass ratio & $Z$ & 0.01 \\
Initial grain size & $a_0$ & 1\,$\mu$m \\
Water-ice mass fraction & $f_{\rm ice}$ & 0.5 \\
Grain material density & $\rho_s$ & 0.6\,g\,cm$^{-3}$ \\
Fragmentation velocity, rock & $v_{\rm rock}$ & 1\,m\,s$^{-1}$ \\
Fragmentation velocity, ice & $v_{\rm ice}$ & 10\,m\,s$^{-1}$ \\
Radial diffusion, vertical mixing & $\delta_r,\ \delta_z$ & $\alpha/3$ \\
Surface accretion height & $z_s$ & $3H_g$ \\
Planetesimal formation rate & $\zeta$ & 0.01 \\
\bottomrule
\end{tabular}
\end{table}

\subsection{Mass budget}
\begin{figure}
\centering
\includegraphics[width=\columnwidth]{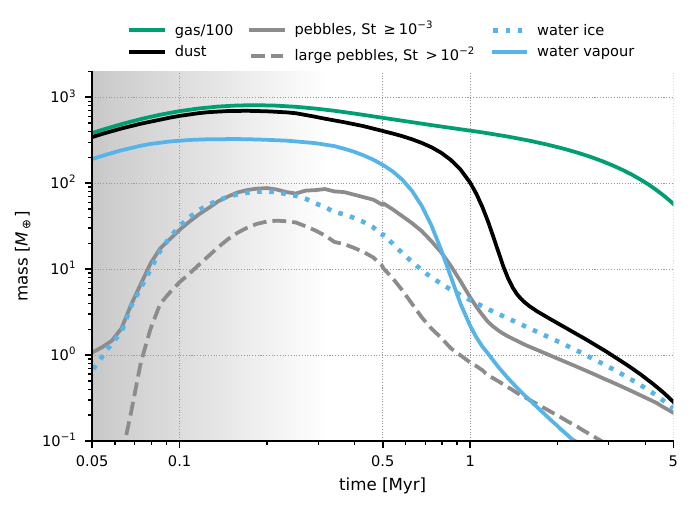}
\caption{The temporal variation of the mass of various disk constituents in the fiducial smooth disk: gas, dust, pebbles, water ice and vapor. No planetesimals form.
\label{fig:mass_budget}}
\end{figure}

Figure~\ref{fig:mass_budget} plots the evolution of the various constituents of the disk mass: gas, dust, and pebbles. The disk grows in mass in all components through the core collapse phase up to about 0.2\,Myr. As the infall rate drops, the gas accretes onto the star or is lost through winds. The dust initially follows the gas, peaks at $690\,\Mearth$ but declines slightly as some grains grow to pebbles. The mass then drops sharply at $\sim 1$\,Myr as the dust pileup at the snowline (Figure~\ref{fig:dust}) drifts onto the star.
Pebbles form beyond the snowline from the coagulation of sticky ice grains and their mass grows as the disk cools. The pebble mass reaches $\sim 90\,\Mearth$ during the Class I stage but then declines precipitously after $\sim 0.5$\,Myr due to rapid drift onto the star once infall ends.
Only about 10\% of the dust grows into pebbles.
The global solid-to-gas ratio in the disk falls from 1\% at 0.2 Myr to 0.3\% at 1 Myr and $\sim 10^{-4}$ after 2\,Myr.

Half the infalling solid mass is ice ($f_{\rm ice}=0.5$). Early on, most of the disk mass lies within the snow line at $\sim 10$\,au so most of the water is vapor, $\sim 300\,\Mearth$ up to 0.3\,Myr and then drops sharply after $\sim 0.5$\,Myr. The ice component closely follows the pebbles as they are co-located beyond the snowline. Drift across the snowline replenishes the inner disk water vapor which is accreting onto the star along with the gas. The rapid decline in vapor after 0.5\,Myr follows the falloff in pebble flux. A residual ice component remains in small grains from infall to the outer disk and slow drift.

Large pebbles with St\,$>0.01$ are also shown here because they're the component that clump together strongly enough to form planetesimals. Their mass follows that of the general pebble population and peaks at $36\,\Mearth$ at 0.2\,Myr.

\section{Planetesimal formation}
\label{sec:planetesimals}
The leading mechanism for the formation of planetesimals is the streaming instability \citep{2005ApJ...620..459Y}, which requires high dust-to-gas ratios and produces self-gravitating pebble clumps.
Numerical simulations quantify these requirements: (i) the pebbles have $\St>\St_{\rm large}=0.01$ and (ii) the midplane dust-to-gas ratio in those pebbles, $\Zmid>1$ \citep{2015A&A...579A..43C, 2021ApJ...919..107L}.
If these conditions are met (and also $\Sigma_g>1$\,g\,cm$^{-3}$ for numerical stability at the outer disk edge), we then convert a fraction, $\zeta=10^{-2}$, of the large pebbles per orbit into planetesimals,
\begin{equation}
\frac{\partial\Sigma_{\rm plt}}{\partial t} = \zeta\Sigma_{\rm d,large}\Omega/2\pi,
\label{eq:planetesimals}
\end{equation}
\citep{2016A&A...594A.105D, 2017A&A...608A..92D}.
We do not consider further dynamical evolution so planetesimals stay where they form.

\begin{figure}
\centering
\includegraphics[width=\columnwidth]{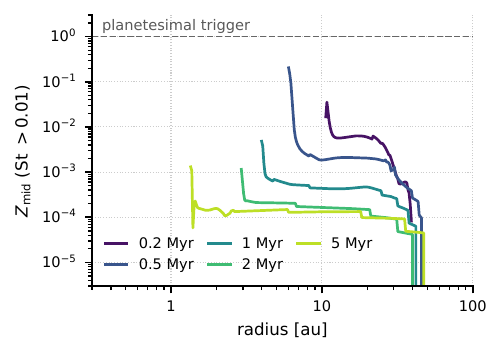}
\caption{
The mass of large dust particles with $\St > 0.01$ relative to gas at the disk midplane at different times. The dashed line at a ratio of 1 represents the trigger for planetesimal formation.
\label{fig:midplane_ratio}}
\end{figure}

Although the model forms tens of Earth masses of pebbles with the requisite large Stokes number, Figure~\ref{fig:midplane_ratio} shows that the midplane dust-to-gas ratio. $\Zmid$ for this population, stays below unity at all radii and times in our model and therefore no planetesimals form. For the fiducial parameter values, the pebble pile up at the snowline due to the traffic jam and cold finger effect is not strong enough to trigger the streaming instability.

\subsection{Parameter exploration}
\label{sec:parameter_exploration}
The lack of planetesimals in our fiducial model motivates the addition of a dust trap in the next section. However, \citet{2018A&A...614A..62D} were able to form planetesimals in a smooth disk with a low dust diffusivity. We explore parameter variations here to confirm their results with our model which treats dust evolution differently and includes a disk wind and surface accretion.

\begin{figure}
\centering
\includegraphics[width=\columnwidth]{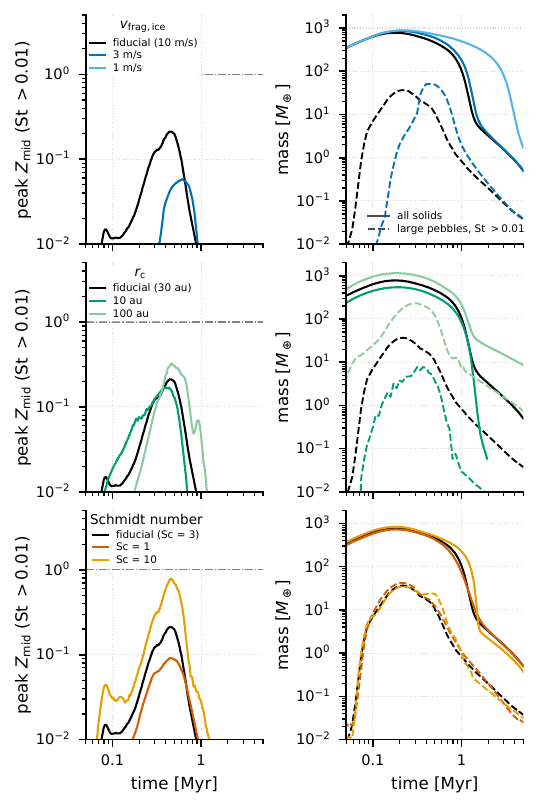}
\caption{
The effect of varying the ice fragmentation velocity (top row), disk centrifugal radius (middle row), and Schmidt number (bottom row), all as a function of time. The left column shows the peak midplane dust-to-gas ratio in large pebbles with $\St>0.01$, and the right column shows the mass in solids and large pebbles.
\label{fig:disk_param_study_smooth}}
\end{figure}

We do not vary the initial dust-to-gas ratio from the fiducial $Z=0.01$ as this has been well studied \citep{2009ApJ...704L..75J, 2015A&A...579A..43C}. We are interested in comparing with cosmochemical constraints for our Solar system and observations of nearby planet-forming regions, all of which are close to $Z\simeq 0.01$.
The other parameters with the strongest effects on the formation and concentration of large pebbles are $\vfrag, r_{\rm cent,f}$ and the Schmidt number, $\Sc=\alpha/\delta$, where the dust diffusivity $\delta$ is the same for the radial and vertical dimensions. These are each changed by various factors of $\sim 3$ relative to fiducial in Figure~\ref{fig:disk_param_study_smooth}.

Particle sizes are limited by fragmentation to a Stokes number, $\St_{\rm frag}\propto \vfrag^2$, so a decrease from the fiducial 10\,\ms\ to 3\,\ms\ for icy grains decreases this by about an order of magnitude. The top row shows that although there can still be considerable mass in large pebbles, their formation occurs later and the midplane density drops further away from the planetesimal trigger. If ice is as fragile as rocks, $\vfrag=1$\,\ms, there are essentially no large pebbles at any point. Note, however, that the low drift speed of small dust grains results in a longer disk lifetime in this case, at least as might be inferred from infrared or millimeter continuum observations.

The second row shows the effect of changing the final centrifugal radius of the disk.
Large disks have longer lives and hold more icy pebbles beyond the snowline than small disks. If not limited by a low $\vfrag$, considerable quantities of dust can grow to large Stokes numbers. However, the midplane density of these particles relative to gas remains well below the planetesimal formation threshold.

The Schmidt number has the biggest effect on the midplane dust-to-gas ratio (third row). High values mean low dust diffusivity and therefore greater vertical settling. The more important effect is actually the lower radial diffusion that narrows the pile up from the cold finger effect. The mass evolution of dust and large pebbles is essentially independent of this number.

\begin{figure}
\centering
\includegraphics[width=\columnwidth]{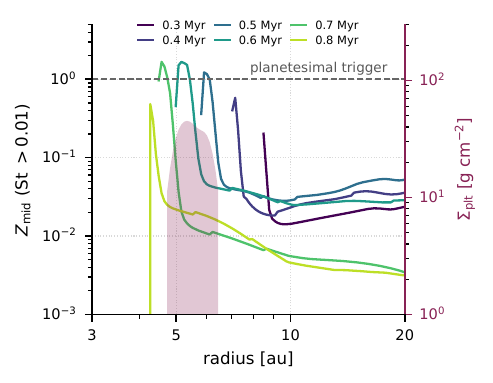}
\caption{The midplane mass ratio of large pebbles to gas for a large disk with sticky ice grains and a high Schmidt number, $r_{\rm cent,f}=100$\,au, $\vfrag=10$\,\ms, $\Sc=10$. This combination triggers planetesimal formation and the surface density of planetesimals is shown with a scale on the right hand side.
\label{fig:midplane_ratio_planetesimals}}
\end{figure}

A combination of these parameters; high $\vfrag$, large $r_{\rm cent,f}$, and high Schmidt number, provide the conditions for planetesimal formation. Figure~\ref{fig:midplane_ratio_planetesimals} plots the midplane density for large pebbles over a narrow time sequence where it exceeds unity. Planetesimals form in a short burst between $\sim 0.5-0.7$\,Myr in a narrow ring from 4.7 to 6.5\,au and a uniform surface density, $\Sigma_{\rm plt}\simeq 45$\,g\,cm$^{-2}$. The $Z_{\rm mid}$ lines here are without the planetesimal sink, i.e., $\zeta=0$ in equation~\ref{eq:planetesimals}, for demonstration purposes. With $\zeta=10^{-2}$ some pebbles are used up and the $Z_{\rm mid}$ lines stay below 1 in a self-regulating process \citep[e.g.,][]{2019ApJ...884L...5S}.

\begin{figure}
\centering
\includegraphics[width=\columnwidth]{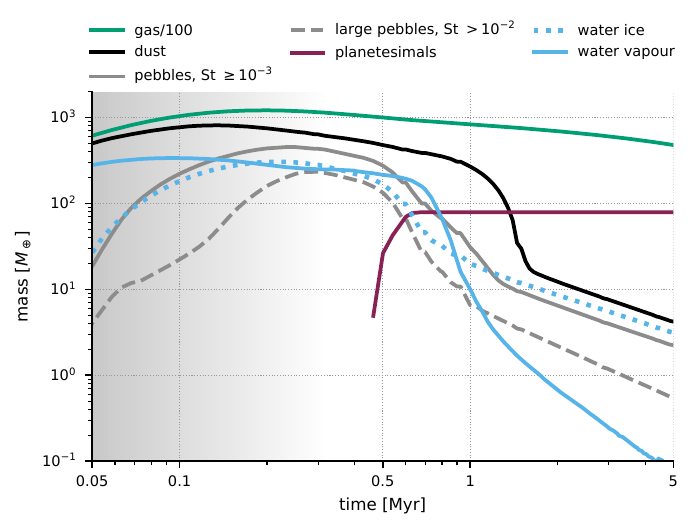}
\caption{The temporal variation of the mass of various disk constituents including planetesimals for the same disk conditions as Figure~\ref{fig:midplane_ratio_planetesimals}: $r_{\rm cent,f}=100$\,au, $\vfrag=10$\,\ms, $\Sc=10$.
\label{fig:mass_budget_rdisk100_schmidt10}}
\end{figure}

Figure~\ref{fig:mass_budget_rdisk100_schmidt10} plots the mass budget and includes planetesimals in this case. Compared to Figure~\ref{fig:mass_budget}, all components of the disk last longer due to its larger size and consequently greater viscous/drift timescales. The planetesimals form in the early Class II stage, reach a total mass of $79\,\Mearth$, and dominate the total solid mass budget by $\sim 1.4$\,Myr.

Further exploration shows that planetesimals form in smaller disks with high fragmentation velocities, $\vfrag=10$\,\ms, and Schmidt number, $\Sc=10$. The total planetesimal mass is $10\,\Mearth$ for $r_{\rm cent,f}=45$\,au and $44\,\Mearth$ for $r_{\rm cent,f}=60$\,au.

To summarize this section, smooth disks form planetesimals only if they are large so as to hold many icy grains, ice does not fragment easily so large pebbles form, and turbulence is low so that these pebbles can concentrate at the snow line. However, if all those conditions are met, planetesimals can form quickly, at $\sim 0.5$\,Myr, consistent with cosmochemical constraints on young ages for some differentiated meteorites in the Solar System. If any one of these conditions are not met, however, early planet formation requires a reversal in the outward pressure gradient to concentrate solids in a dust trap.

\section{Ringed disk model}
\label{sec:ring}
\begin{figure*}
\centering
\includegraphics[width=\textwidth]{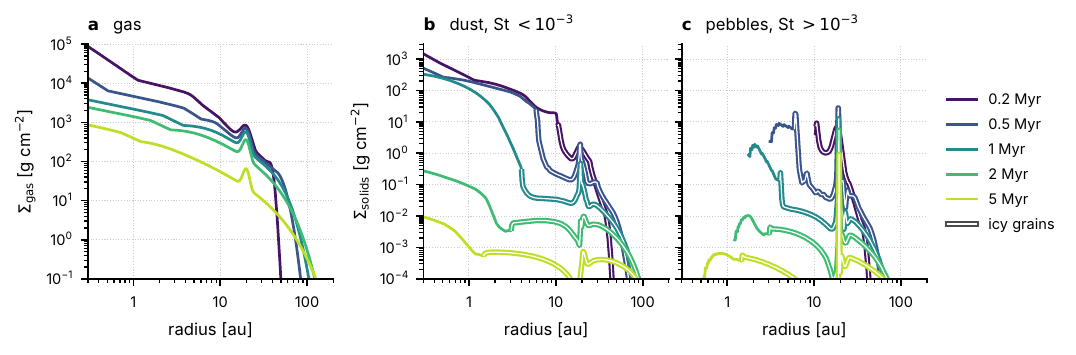}
\caption{The surface density of gas, dust, and pebbles as a function of time as in Figure~\ref{fig:dust} but with a pressure bump at 20\,au.
\label{fig:dust_ring}}
\end{figure*}
We have confirmed previous results that a smooth disk only forms planetesimals in particular fine-tuned circumstances, and only at the snowline. However, observations of Class II disks show almost ubiquitous substructure \citep{2020ARA&A..58..483A}, most commonly dust rings, often multiple and over a wide range of radii not generally coincident with molecular snowlines \citep{2019ApJ...872..112V}. These are widely interpreted as dust trapped in localized maxima or ``bumps'' in the gas pressure \citep{2012A&A...538A.114P, 2018ApJ...869L..46D}.
Although such pressure bumps can be induced by a planet, there are several plausible mechanisms that could happen at early times before a planet is formed, such as infall, winds, dead zones, and (M)HD instabilities \citep[see review by][]{2023ASPC..534..423B}.

Whatever the cause, pressure bumps alter the gas rotation speed and thereby the pebble drift. The dust-to-gas ratio is enhanced in a ring, providing a path to planetesimal formation. To account for this in our model while remaining agnostic about the particular mechanism, we parameterize a bump as a multiplicative Gaussian enhancement of the gas surface density,
\begin{equation}
B(r)=1+A\exp\left[-\frac{(r-r_b)^2}{2w_b^2}\right].
\end{equation}
That is, the bump is located at radius $r_b$ with width $w_b$ and strength $A$.
This factor is applied to the smooth gas profile from \S\ref{sec:disk_gas} at each time step from the start, $\Sigma_g \rightarrow B\Sigma_g$, so the ring does not move, viscously spread, or otherwise evolve. This is partly for simplicity and also for isolating the effect of the contrast on the dust evolution.

We expect the ring width to be comparable to the gas scale height as that is the natural scale over which pressure perturbations communicate \citep{2018ApJ...869L..46D}.
The pressure gradient required to maintain a ring changes its rotation speed and, if too high, the Rossby wave instability breaks the ring into vortices (that ultimately merge into a single large vortex). As our model is azimuthally symmetric we restrict the bump strength, $A$, to be at or below the line of marginal stability for isothermal gas in \citet{2016ApJ...823...84O},
\begin{equation}
A_{\rm MS} = 0.202 \left(\frac{w_b}{H_g}\right)^{5.72},
\label{eq:ring_stability}
\end{equation}
for $0.5 \le w_b/H_g \le 2$.

Figure~\ref{fig:dust_ring} shows the surface density evolution of gas, dust, and pebbles for the fiducial disk as in Figure~\ref{fig:dust} but with a ring at $r_b=20$\,au with $A=2$ and $w_b=1.5H_g$.
The pressure bump traps dust and the surface density enhancement is amplified for higher Stokes number because it is more radially concentrated,
\begin{equation}
w_d\approx w_b\sqrt{\frac{\delta_r}{\delta_r+\St}},
\end{equation}
\citep{2018ApJ...869L..46D}.
This means the $\St=0.01$ large pebble ring width is about an order of magnitude narrower than the gas for $\delta_r=10^{-4}$ (Schmidt number, $\Sc\simeq3$). For our fiducial disk, this corresponds to just 0.2\,au. Combined with the vertical settling, the dust-to-gas ratio increases by about a factor $\sim 10^2$ and exceeds the threshold for planetesimal formation.

\begin{figure}
\centering
\includegraphics[width=\columnwidth]{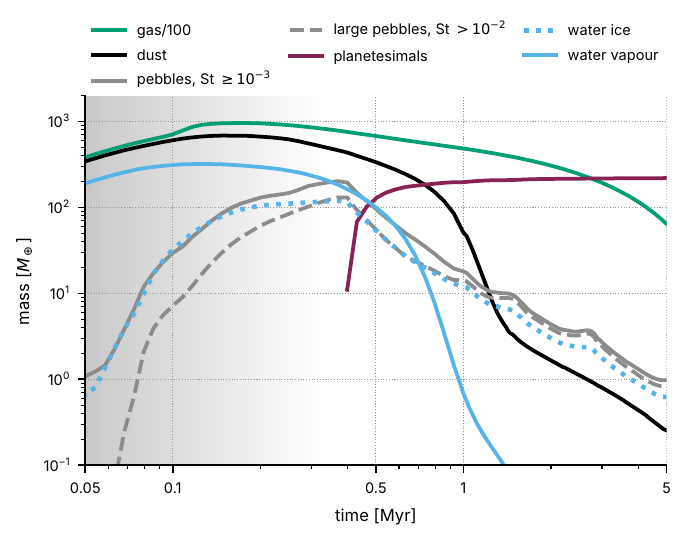}
\caption{The mass budget for the fiducial smooth disk with a ring at 20\,au ($A=2$, $w_b=1.5H_g$).
\label{fig:mass_budget_ring}}
\end{figure}

Figure~\ref{fig:mass_budget_ring} plots the mass budget and shows that $\sim 130\,\Mearth$ of planetesimals form by 0.5\,Myr, rising to $\sim 200\,\Mearth$ by 1\,Myr, and then flattening out as the outer disk reservoir is used up.
Planetesimals dominate the solid mass by about 0.7\,Myr but the bump maintains moderately high dust and pebble masses, about an order of magnitude higher in sum than the fiducial smooth disk in Figure~\ref{fig:mass_budget}, at late times throughout the Class II phase.

The trapping of icy pebbles in the ring leads to a steeper decline in the water vapor content relative to the smooth disk (Figure~\ref{fig:mass_budget}). This is qualitatively consistent with JWST/MIRI observations \citep{2023ApJ...957L..22B, 2024ApJ...975...78R}, though a quantitative comparison would require much more detailed modeling as the emission is optically thick and comes from a thin layer on the disk surface whereas the pebbles lie close to the midplane.

\subsection{Parameter exploration}
Clearly dust traps are promising sites for planetesimal formation. Here, we examine how robust this by varying the strength of the bump, its location, and the fragmentation velocity, $\vfrag$.

\begin{figure}
\centering
\includegraphics[width=\columnwidth]{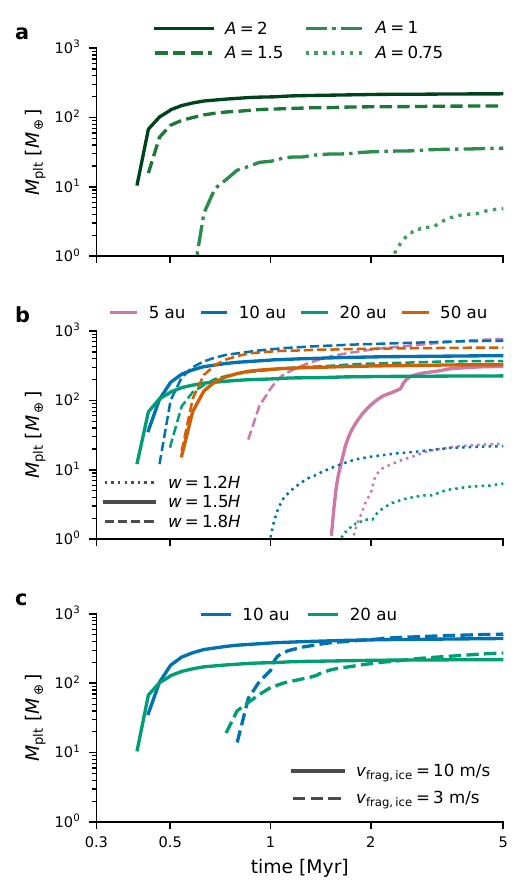}
\caption{
Planetesimal mass versus time for rings that are Rossby-wave stable in isothermal gas. (a) Ring at 20 au, $w_b = 1.5H_g$, for amplitudes $A = 2$, 1.5, 1 and 0.75. (b) Rings at 5, 10, 20 and 50 au with $w_b = 1.2$, 1.5 and $1.8H_g$ at marginally stable strengths, $A = 0.57$, 2.05, 5.83 respectively (the 50\,au ring is for $r_{\rm cent,f}=100$\,au).
(c) Rings at 10 au and 20 au with $w_b = 1.5H_g, A=2$, for $v_{\rm frag,ice} = 10$ and 3\,m\,s$^{-1}$.
\label{fig:ring_planetesimal_mass}}
\end{figure}

Figure~\ref{fig:ring_planetesimal_mass} plots the planetesimal mass versus time for a set of models. The top panel shows that the mass decreases as the strength of the pressure bump is reduced for the same $r_b=20$\,au, $w_b=1.5H_g$ model as Figures~\ref{fig:dust_ring},\ref{fig:mass_budget_ring}.
Because the gas scale height decreases with time as the disk cools, the width also decreases in this prescription and the gradient of the pressure bump steepens.
For $A\geq 1.5$, the pressure gradient is strong enough to trap dust at early times and the pebble drift is trapped resulting in a large planetesimal mass. 
As $A$ drops below 1, the pressure gradient is insufficient to trap pebbles until later when much of the outer disk has drained onto the star. Thus the planetesimal mass is much lower and essentially zero for $A\lesssim0.7$.

The middle panel varies the ring location and width. The strength is varied to keep the ring Rossby stable following equation~\ref{eq:ring_stability}. For $w_b=1.5H_g$ (solid lines), planetesimals form early at $r_b=10, 20$\,au in the fiducial disk ($r_{\rm cent,f}=30$\,au) as the pressure bump is strong enough to trap pebbles and quickly reach the planetesimal trigger. Planetesimals continue to form as pebbles drift into the trap so the final mass for the 10\,au ring is greater than that for 20\,au as there is more mass outside the ring. The 50\,au ring is for a large disk with $r_{\rm cent,f}=100$\,au and it also quickly forms a large mass of planetesimals though slightly slower than the rings at smaller radii due to the longer pebble growth times at the slower rotation speeds.
In each case, the wide rings form more planetesimals because the stability threshold allows much stronger pressure bumps, $A=5.83$ versus 2.05 for $w_b/H_g=1.8$ and 1.5 respectively which trap more of the drifting solids. The planetesimal threshold is reached slightly later, however, due to the lower initial pebble concentration.
The narrow rings, $w_b/H_g=1.2$, are so weak, $A=0.57$, that they cannot initially trap and concentrate particles to the planetesimal threshold (as in the top panel) and must wait until later times when the scale height and therefore ring width is significantly smaller. By this time the reduced pebble flux leads to low final planetesimal masses or, in for the 50\,au ring, no planetesimals at all.

The 5\,au ring (with $r_{
m cent,f}=30$\,au) has a slightly different behavior because it is initially inside the snowline. This means the particles that drift through are rocky grains that are too fragile to grow to large Stokes numbers. Once the snowline moves inside the ring, at around 0.6\,Myr (Figure~\ref{fig:gas}), the icy grains can survive, grow, concentrate and the planetesimal mass quickly grows. In this case, the outer edge of the wider ring starts the process earlier.
No planetesimals form for $r_b < 5$\,au as the pebble flux is very low by the time the snowline passes through the ring.

The main effect of the snowline on planetesimal formation is the abrupt decrease in the fragmentation velocity. That is explicitly shown in the lower panel for rings at 10 and 20\,au where the grains are icy. The $\vfrag=10$\,\ms\ is the fiducial value and are the same tracks as in the middle panel. If icy grains are more fragile, $\vfrag=3$\,\ms, then the fragmentation barrier is reached at a Stokes number $\sim 11$ times lower and the drift speed is correspondingly lower. That delays the start of planetesimal growth but it does not prevent it as the particles still grow to $\St>0.01$. Moreover more of the solid mass is trapped so the final planetesimal mass ends up slightly greater.
However, icy grains do not reach the threshold Stokes number of 0.01 if they are as fragile as rocks, $\vfrag=1$\,\ms, and no planetesimals form (as for rings $<5$\,au that lie within the snowline discussed above).

\section{Observational implications}
\label{sec:observations}

\begin{figure}
\centering
\includegraphics[width=\columnwidth]{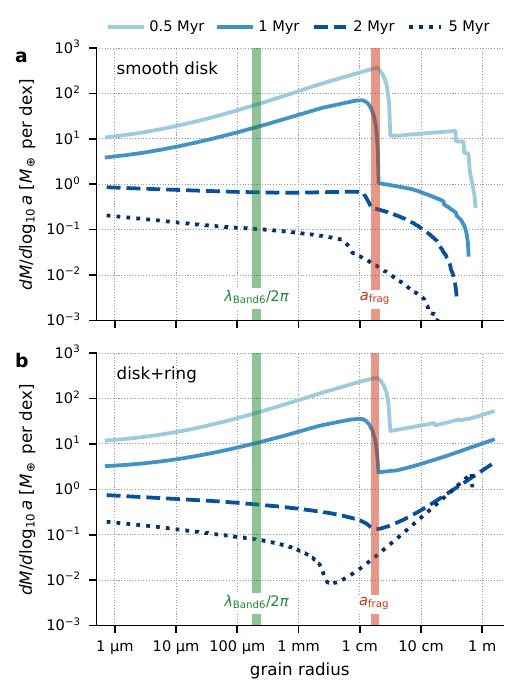}
\caption{The global disk mass distribution of dust and pebbles per dex in particle size, $dM/d\log_{10}a$, color coded by age from 0.5 to 5\,Myr.
The top panel shows the fiducial smooth disk and the lower panel shows the same disk with a ring at 20\,au ($A=2$, $w_b=1.5H_g$).
The green vertical line marks $a=\lambda/2\pi$ at $\lambda=1.3$\,mm corresponding to the size that ALMA Band 6 observations are most sensitive to.
The red vertical line shows the fragmentation size of rocky grains inside the snow line at 1\,Myr. Larger particles are icy and lie in the outer disk or, for the lower panel, trapped in the ring.
\label{fig:size_distribution}}
\end{figure}

One of the motivations for this work is to interpret ALMA observations of planet-forming disks at millimeter wavelengths in the context of cosmochemical evidence for early planetesimal formation in the Solar System. Continuum observations at wavelength $\lambda$ are sensitive to only a small range of particle sizes and essentially blind to sizes $a>\lambda/2\pi$.
Figure~\ref{fig:size_distribution} plots the evolution of the mass distribution of dust and pebbles in physical size rather than Stokes number, integrated over the full disk, for the fiducial smooth disk and ring. Once a disk forms, particles grow quickly up to the fragmentation limit, $\sim 2$\,cm, for rocky grains and $\sim 2$\,m for icy particles. At early times, up to $\sim 1$\,Myr, the largest rocky fragments with centimeter sizes make up the bulk of the dust and pebble mass. Because large particles drift faster, the mass distribution from microns to centimeters flattens with time. The ring, however, traps icy particles which can grow up to a larger fragmentation limit and these meter size boulders (with Stokes values near unity) dominates the dust/pebble component by 2\,Myr.
The plot also shows the range of sizes that a Band 6 ALMA observation at 1.3\,mm is most sensitive to. Clearly, considerable extrapolation is required to translate a single flux measurement to a solid mass, even ignoring any planetesimal component.

To estimate what ALMA might observe in Band 6, we convert the dust/pebble population at each radius to an absorption and scattering opacity at $\lambda=1.3$\,mm using Mie theory and optical constants from \citet{2018ApJ...869L..45B} (with geometric limits for the largest sizes beyond the tabulation). We then follow the methodology in this same paper to determine the specific intensity using the midplane temperature calculation described in \S\ref{sec:temperature}. This is then summed over the disk to provide the total flux as a function of time. We assume that that the disk is face-on which is the most favorable geometry for the optically thin assumption used later.

Our model particle density, $\rho_s=0.6$\,g\,cm$^{-3}$, is a factor of 2.8 lower than the compact grains in \citet{2018ApJ...869L..45B}. Multi-wavelength studies also favor porous grains and a higher carbon content \citep{2022A&A...668A.104S, 2025ApJ...990..183U}. To provide a range that encapsulates the uncertainty in material properties, we use two models: DSHARP-p, a porous grain model with 64\% vacuum to match our $\rho_s$ with the same silicate and ice composition in \citet{2018ApJ...869L..45B}; and RICCI, a model with porous grains and a mixture of silicates, amorphous carbon, and water \citep{2010A&A...512A..15R}. In each case, the calculated opacity without water ice was used for grains inside the snowline though this did not greatly affect the results in practice as this region of the disk is always optically thick.

The calculated flux, $F_\nu$, is then converted back to an observer's mass using standard assumptions of low dust optical depth, $M_{\rm obs} = F_\nu d^2 / \kappa_\nu B_\nu(T_d)$, for an average temperature of 20\,K and opacity, $\kappa_\nu = 2.3\,{\rm cm^2\,g^{-1}}\,(\nu/230\,{\rm GHz})^{0.4}$ as in \citet{2013ApJ...771..129A}. The distance, $d$, cancels out in the translation from specific intensity to flux and then flux to observer's mass.

\begin{figure}
\centering
\includegraphics[width=\columnwidth]{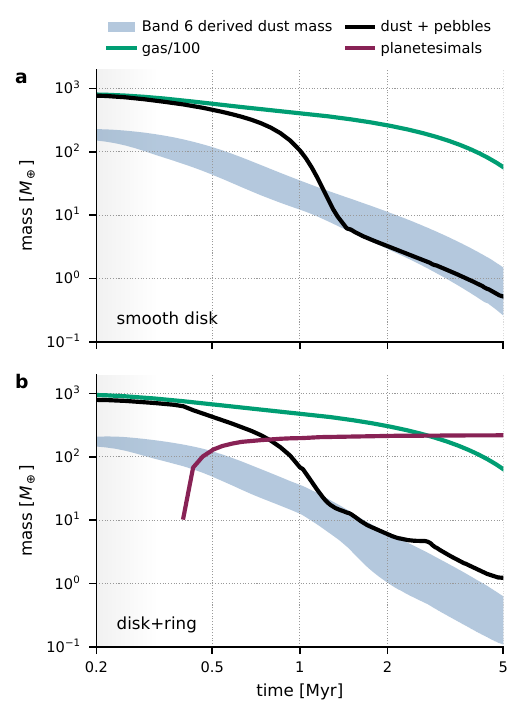}
\caption{
The dust mass derived from ALMA Band 6 ($\lambda=1.3$\,mm) continuum emission compared with the model mass budget. As with Figure~\ref{fig:size_distribution}, the top panel shows the fiducial smooth disk and the lower panel shows the same disk with a ring at 20\,au ($A=2$, $w_b=1.5H_g$). The range of derived ALMA masses represents different opacity prescriptions (see text).
\label{fig:alma_masses}}
\end{figure}

Figure~\ref{fig:alma_masses} plots the ALMA derived dust mass, bracketed below by the DSHARP-p and above by the RICCI opacity choices, versus the solid and gas content of the fiducial disk and ring models. Up to about 1\,Myr, this observer's mass is about a factor 3--10 below the actual dust mass in both disks, mainly due to the high optical depth of the 1.3\,mm emission. However, for the smooth disk after $\sim 1.5$\,Myr, once the inner disk drains after the temporary slowdown at the snowline, the optical depth decreases, and the observer's mass actually matches the true mass. Note, however, correcting by the ISM gas-to-dust ratio of 100 for the initial conditions in the collapsing core, the observer's total disk mass, $100M_{\rm obs}$, is about two orders of magnitude below the the model value, which is essentially all gas due to the loss of solids.

\begin{figure*}
\centering
\includegraphics[width=\textwidth]{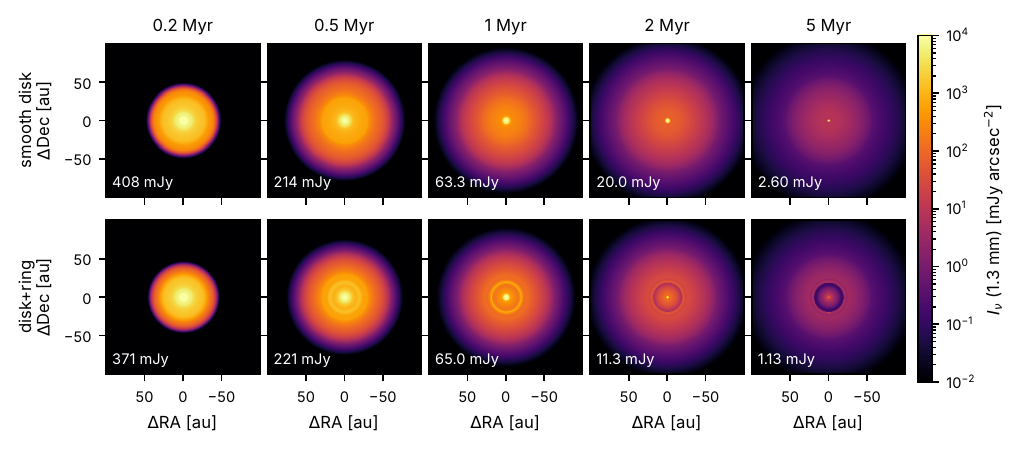}
\caption{Simulated $\lambda 1.3$\,mm continuum images of the fiducial smooth disk (top row) and the disk with a pressure bump at 20\,au (bottom row; $A=2, w_b=1.5\,H_g$) at 0.2, 0.5, 1, 2 and 5\,Myr. Each image is computed from the model's local grain size distribution with the RICCI opacity (see text). The disks are face-on at 140\,pc and shown on logarithmic color scale with no beam convolution or noise. The total flux density is given in the lower left corner of each panel.
\label{fig:simulated_images}}
\end{figure*}

For the ring disk, the ALMA derived mass remains below the true dust/pebble mass throughout the evolution due to the high optical depth in the dust trap \citep[see also][]{2022A&A...668A.104S, 2026ApJ...997..192G}. The planetesimals with their high mass but proportionally tiny area, are completely invisible. At 2\,Myr, the discrepancy in solid mass is a factor of $\sim 40-200$ depending on the opacity prescription.

We also carried out the same analysis for ALMA Bands 3 and 7 ($\lambda=3, 0.9$\,mm respectively) and found similar results. This is not too surprising given the large range of grain sizes compared to the small change in wavelength between these bands. However, resolved ALMA observations provide different ways to weigh a disk.
And indeed both kinematic signature of self-gravity \citep{2025ApJ...984L..17L} and gas surface density estimates derived from CO and dust radii \citep{2024ApJ...976...50W}
indicate large gas masses and very low dust-to-gas ratios in Class II disks.

The early formation of planetesimals implies substantial disk evolution at $\sim 0.5-1$\,Myr in the late Class I to early Class II phase. Observations show optically thick emission in Class 0 and I disks \citep{2023ApJ...951....8O,2026A&A...705A..96M}, but substructures have been mapped in the later stages of this evolutionary period \citep{2020Natur.586..228S,2025A&A...700A.235H} and more data will soon be coming through recently approved ALMA programs.

Figure~\ref{fig:simulated_images} sweeps out the radial intensity profile used for the flux calculation here to create simulated (infinite resolution, noise-free) images of the fiducial smooth disk and ring from 0.2\,Myr to 5\,Myr.
The bright, compact center is the optically thick disk inside the shrinking snowline. The outer disk is optically thick at 0.2-0.5\,Myr. The lower contrast intensity jump at $\sim 30$\,au at these times is due to the core collapsing within this radius and only small particles drifting outward with the gas. This infall fossil is essentially gone by 1\,Myr at about the same time as the 20\,au pressure bump becomes a prominent narrow ring. Most of the solids are quickly converted to planetesimals and the ring fades by 2\,Myr leaving a gap and very faint inner disk. The ring is about half the brightness of the smooth disk, despite containing more solids.

\begin{figure*}
\centering
\includegraphics[width=\textwidth]{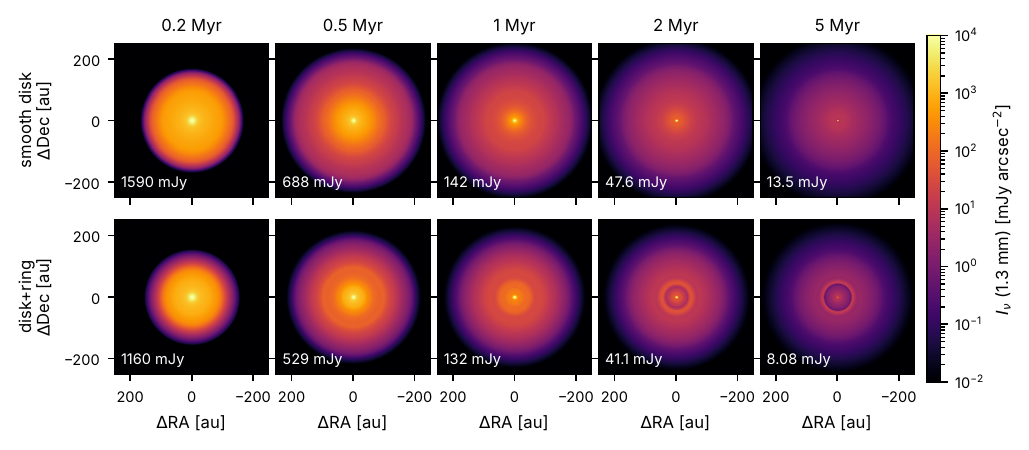}
\caption{Simulated $\lambda 1.3$\,mm continuum images of the large disk, $r_{\rm cent,f}=100$\,au, with weak dust mixing (Schmidt number $\Sc=10$) in Figure~\ref{fig:mass_budget_rdisk100_schmidt10}. The top row shows the smooth disk and the bottom row shows the same disk with a wide pressure bump at 50\,au ($A=2, w_b=2\,H_g$). The disks are face-on at 140\,pc and shown on logarithmic color scale with no beam convolution or noise. The total flux density is given in the lower left corner of each panel.
\label{fig:simulated_images_rc100}}
\end{figure*}

The narrow substructures in this small disk would be hard to detect. The large disk with $r_{\rm cent,f}=100$\,au, also formed planetesimals early at the snowline as long as the ice did not fragment below 10\,\ms\ and the turbulent dust diffusion was low  (Figure~\ref{fig:mass_budget_rdisk100_schmidt10}). 
The simulated image, and one with a wide ring at 50\,au, are presented in Figure~\ref{fig:simulated_images_rc100}. The general picture remains the same, but on a larger angular scale and greater total flux.

Planetesimal formation at the snowline does not produce a detectable effect in these images due to the small angular extent and high optical depth of the dust trap there. The outer wide ring is detectable but is relatively weak and only produces $8\,\Mearth$ of planetesimals, and due to the greater orbital timescales, relatively late at $\gtrsim 2$\,Myr. Though not directly comparable with our Solar System, however, such wide rings at large radii are much easier to study and provide a way to test these and similar ideas of disk structural evolution \citep{2021MNRAS.501.2934C}.

\section{Summary and Conclusions}
\label{sec:summary}
Building on numerous published works, we have created a model that includes a collapsing core, disk evolution through viscous accretion and MHD winds, grain growth from microns to meters with ice sublimation and condensation, and planetesimal formation. We show the evolution of the mass budget, in terms of core/star/disk and, within the disk, gas/dust/pebbles/planetesimals and water ice/vapor. We show the surface density profiles of the disk components, the temporal evolution of the particle size distribution, and the observed millimeter emission.

In the fiducial model, the core mass is $1.25\,\Msun$ and falls onto a disk with centrifugal radius 30\,au. The final stellar mass is $1\,\Msun$, of which about one third is from direct infall and the rest is accreted through the disk. The disk gas mass peaks at $0.24\,\Msun$ at 0.2\,Myr and then declines slowly. The total mass of dust that passes through the disk is $3100\,\Mearth$, half of which sublimates as water vapor. 95\% of the rocky grains accrete onto the star within 1\,Myr and only $\sim 100\,\Mearth$ in the 4\,Myr afterwards. As the solids drift onto the star, passing through the traffic jam at the snowline, the global dust-to-gas ratio plummets from $\sim 10^{-2}$ at 0.5\,Myr to $\sim 10^{-4}$ by 2\,Myr.

Planetesimal formation requires a localized solid-to-gas ratio greater than unity in large pebbles, $\St>0.01$, to trigger the streaming instability. The fragmentation velocity, $\vfrag$ is the determining factor as the maximum particle size is generally limited by the fragmentation barrier, $\propto\vfrag^2$. Even with robust icy grains, $\vfrag=10$\,\ms, no planetesimals form in the fiducial model. However, with a larger disk that provides a greater icy pebble reservoir and a low dust diffusivity (Schmidt number), planetesimals can form at the snowline, beginning at $\sim 0.5$\,Myr and reaching $\sim 80\,\Mearth$ by 0.7\,Myr.

Pressure bumps greatly aid planetesimal formation, allowing solid concentrations to exceed the planetesimal trigger at radii $\geq 5$\,au over a wider range of disk conditions including lower Schmidt numbers, and lower fragmentation velocities. As long as the pressure gradient, and therefore dust trap, is strong enough, $>200\,\Mearth$ of planetesimals can form, beginning within 0.5\,Myr for $\vfrag=10$\,\ms\ and within 1\,Myr for more fragile grains with $\vfrag=3$\,\ms.
However, no planetesimals are formed if icy grains are as fragile as rocky grains, $\vfrag=1$\,\ms, because particles are unable to grow to the high Stokes number for the streaming instability to take effect.

To first order, we confirm key findings from existing literature, including some papers written over a decade ago. Our focus is more on how to interpret ALMA continuum observations at millimeter wavelengths and what a Solar System analog with a $\sim 20\,\Mearth$ Jupiter core at 1\,Myr would look like. Observed fluxes underestimate solid masses during the Class I and early Class II evolutionary stages up to $\sim 1$\,Myr due to high optical depth. At later times, the millimeter flux may actually be a reasonable measure of the dust and pebble mass but this is because of low optical depth due to the loss of solids and the gas mass would be severely underestimated by multiplying by the ISM gas-to-dust ratio of 100. Whether at the snowline or in pressure bumps, planetesimal formation can quickly dominate the solid mass budget but be completely invisible. Looking for Solar System analogs via substructures in the Class I stage would require extremely high resolution and fidelity observations but progress can come through population synthesis studies using similar models with broader rings at larger radii compared to the growing library of ALMA images of young disks.

The model presented here blends together many disk processes including the relatively new aspects of disk winds and surface accretion that have not (to our knowledge) all been included together before. All the code was created by generative AI, though with careful vetting, and is publicly available\footnote{github.com/interstellarmedium/dust-pebbles-planetesimals}.
This paper began as a didactic exercise for the author and the text is written in this manner with the hope that it is useful for others. When used responsibly, AI can open access for more people to contribute, accelerate our understanding, and advance science.


\bigskip
Software:
\texttt{AstroPy} \citep{2013A&A...558A..33A, 2018AJ....156..123A, 2022ApJ...935..167A}, 
\texttt{matplotlib} \citep{2007CSE.....9...90H};  
\texttt{NumPy} \citep{2020Natur.585..357H};
\texttt{SciPy} \citep{2020NaMet..17..261V}.

\bigskip
\begin{acknowledgements}
The author used Anthropic's Claude (Opus 5.5) to assist with code creation and literature discovery. He reviewed and vetted all python scripts and verified the literature against primary sources using NASA SciX. The author wrote the manuscript independently with AI assistance only for spell checking and small stylistic edits.
The key questions addressed here of how many planetesimals form in Class I disks and what a young Solar System analog would look like with ALMA was inspired by talks and conversations at meetings in Charlottesville, Beijing, and Taipei in late 2026. The author thanks the organizers and participants.
This work was supported by NSF-AST 2407548.
\end{acknowledgements}


\bibliography{export-bibtex}
\bibliographystyle{apj}

\end{document}